\documentclass[preprint,12pt]{elsarticle}

\usepackage{amssymb, amsmath, amsfonts, amsthm}
\usepackage{extarrows}
\usepackage{enumitem}
\usepackage{mathrsfs}
\usepackage{textcomp}
\usepackage{wrapfig}
\usepackage{sidecap}
\usepackage{latexsym}
\usepackage{subcaption}
\usepackage{cases}

\usepackage{rotating}
\usepackage{multirow}
\usepackage{booktabs}
\usepackage{multicol}
\usepackage{caption}
\usepackage{color}
\usepackage{import}
\usepackage{blindtext}
\usepackage{hyperref}
\usepackage{url}
\usepackage{mathrsfs}

\usepackage{amssymb}
\usepackage{amsmath}

\journal{Computer and Mathematics with Applications}

\begin{document}

\begin{frontmatter}

\title{A Numerical Comparison of Multi--Electrode Array Model and Surrogate Approaches for Derived Cardiac Tissues}

\author[a,b]{Sofia Botti}
\author[a,b]{Marco Favino}

\affiliation[a]{organization={Euler Institute, Università della Svizzera Italiana},%
            city={Lugano},
            country={Switzerland}}

\affiliation[b]{organization={Faculty of Mathematics and Computer Science, UniDistance Suisse},%
	city={Brig},
	country={Switzerland}}

\begin{abstract}
Recent advances in \textit{in--vitro} cardiac tissue engineering and high--resolution electrophysiological measurement technologies have enabled
detailed investigation of the electrical activity of human induced pluripotent stem cell--derived cardiomyocytes (hiPSC--CMs).
In this context, multi--electrode array (MEA) devices are widely used to record extracellular field potentials and characterize the electrical activity of two--dimensional cardiac cell cultures.{
Numerical simulations can support the interpretation of MEA signals by relating the recorded signals to the underlying electrical dynamics.

Different modeling approaches have been proposed for the numerical simulation of MEA experiments.
While the classical Bidomain model provides an accurate description of some electrophysiological quantities,
it does not explicitly account for the interaction between the cardiac tissue and the recording device.
In contrast, the full MEA model describes the complete coupling between the cardiac monolayer and the MEA device.
Although these approaches aim to describe the same physical system, their different modeling assumptions may affect both the predicted quantities and the computational cost of the simulations.}

In this work, we compare two classical modeling approaches for the simulation of 2D \textit{in--vitro} cardiac tissues: \textit{(i)} the classical Bidomain model and \textit{(ii)} the full MEA model accounting for electrode--tissue interaction. In addition, we propose \textit{(iii)} a Bidomain formulation with grounding boundary conditions, referred to as BIDO-G. {
We present the mathematical formulation of the three models, with particular attention to the treatment of boundary conditions,
and their computational cost.
A systematic numerical comparison is then performed to assess the accuracy of the classical Bidomain and BIDO-G models against the full MEA model as the numerical reference, and to compare the computational efficiency of all three models.
The results provide practical indications on the trade--off between modeling accuracy and computational cost when simulating \textit{in--vitro} cardiac tissue experiments and MEA recordings.}

\end{abstract}


\end{frontmatter}

\section{Introduction}
\label{Intro}

{
Human induced pluripotent stem cell--derived cardiomyocytes (hiPSC--CMs) \cite{Review,Kussauer2019} have emerged as valuable human \textit{in-vitro} models for studying cardiac electrophysiology, disease mechanisms, and pharmacological responses. Their ability to reproduce several features of cardiac electrical activity makes them particularly attractive for applications in drug screening and safety pharmacology.
Cells are typically cultured as a thin, two-dimensional layer, forming a cardiac monolayer. Although the electrophysiological properties of individual cells are fundamental for characterizing their behavior, the electrical activity of a cardiac monolayer also depends on the spatial organization of the cells and on the propagation of the excitation wave through the tissue.

Multi-electrode arrays (MEAs) are devices widely used to record field potentials (FPs) from engineered cardiac monolayers,
providing a non-invasive tool for assessing electrophysiological properties and drug response \cite{MEA_1,MEA_2,MEA_3,MEA_4,Sala2017,Tertoolen2017}.
The FP is the electric tension measured by each microelectrode with respect to a part of the boundary of the monolayer,
which is grounded.
FP reflects the extracellular electrical activity generated by the underlying tissue.

Numerical simulations are important because they provide a means to relate the electrical activity of the cardiac tissue to the extracellular signal measured by the MEA. In particular, mathematical models can be used to investigate how cellular electrophysiological properties, tissue organization, and propagation of the excitation wave contribute to the morphology of the recorded FP. This is particularly relevant for MEA measurements, for which the relationship between the underlying cellular activity and the recorded extracellular signal is not direct and may be difficult to interpret from experimental data alone. Mathematical and numerical models therefore provide a complementary approach for interpreting MEA recordings and for predicting changes in the extracellular signal under different electrophysiological conditions or pharmacological perturbations \cite{Coudier, Coudière2017, Botti_MEA, MEA_1, MEA_2}.

}

The electrophysiology of cardiac monolayers is commonly described by the bidomain model,
which provide a homogenized representation of the intracellular and extracellular media as two superimposed continua
coupled through the ionic dynamics across the cell membrane.
The resulting mathematical formulation is a coupled system in which two partial differential equations,
expressing charge balance in the two media, which
interact with a stiff system of ordinary differential equations governing membrane kinetics.
The unknowns of the bidomain model, are the intracellular potentials $u_i$ and extracellular potentials $u_e$,
together with a set of ionic variables, which altogether define the state of the electrophysiological system.
These models have been the subject of extensive analytical and numerical investigation;
see, e.g., \cite{Trayanova2023,Ni2023} and the references therein.
In particular, their well-posedness, stability properties, and numerical approximation
through finite element, finite volume, and operator-splitting techniques
are now well understood~\cite{Jæger2023,Coudière2017,Coudière2019,Pezzuto2016,Ammar_2023}.

{
The numerical simulation of MEA devices and the subsequent evaluation of FPs are commonly based on two distinct modeling approaches.
The first approach is based on the classical bidomain model \cite{pavarino, sundnes}.
In this framework, the interaction between the cardiac tissue and the MEA device is completely neglected,
including both the influence of the recording electrodes on the electrical propagation in the tissue and the grounding boundary conditions.
The FPs are then obtained as post-processed quantities by evaluating the extracellular potential, $u_e$, at the centers of the recording electrodes.
While the recorded FP does not coincide with the pointwise extracellular potential,
this approach allows the response of different MEA configurations (e.g., different numbers, arrangements, or shapes of recording electrodes)
to be evaluated in a post-processing step from a single bidomain simulation.
}

The second approach, instead, is based on full MEA models. In this framework, the standard bidomain model is extended to include a fully coupled formulation with the MEA device~\cite{Moulin,Coudier}, accounting for both the grounding boundary conditions and the effects of the recording electrodes on the electrical propagation.
From a mathematical viewpoint, this approach modifies the boundary conditions governing the extracellular potential and introduces a set of ordinary differential equations
descriving the coupling between the tissue and the device.

Although MEA models provide a more physically consistent description of the measurement process, they also increase the computational complexity. Besides introducing one additional ordinary differential equation per recording electrode, a separate simulation is required for each MEA configuration (e.g., different numbers, arrangements, or shapes of the recording electrodes), since the geometry and coupling conditions explicitly depend on the device.

{
Driven by the observation that recording electrodes are designed to have a negligible effect on the electrical propagation, and by the post-processing strategy commonly adopted for the evaluation of field potentials, we propose an alternative approach, referred to as the BIDO-G (grounded bidomain) model.

In this approach, for a given tissue geometry, the bidomain equations are solved only once by incorporating the grounding boundary conditions typically adopted in full MEA models. The effects of the recording electrodes on the electrical propagation are instead neglected.
The field potentials are then computed in a post-processing step by solving only the ODEs describing the electrode–tissue coupling on the previously computed solution.
This strategy decouples the bidomain equations from the electrode ODEs, allowing different MEA configurations to be considered without repeating simulation with full MEA models.

In this work, we perform a detailed comparison among three approaches for the simulation of MEA devices and the evaluation of field potentials: \textit{(i)} the fully coupled MEA formulation, which is taken as the reference model; \textit{(ii)} the classical bidomain model, in which the extracellular potential $u_e$ is used as an approximation of the field potentials; and \textit{(iii)} the proposed BIDO-G model.

Through an extensive numerical comparison,
we show that the introduction of grounding boundary conditions into the bidomain model constitutes the minimal structural modification
required to obtain quantitatively reliable field potentials without explicitly modeling the electrode dynamics.
At the same time, the fully coupled MEA formulation provides the most physically consistent representation of the recording process,
at the cost of additional, yet controlled, computational complexity.
Finally, we assess the computational trade-offs between modeling fidelity and runtime efficiency by analyzing mesh dependence, solver performance,
and scalability with respect to the number of recording electrodes.}

In addition, we describe a time integration strategy for both the full MEA and the proposed BIDO-G models, obtained by extending classical operator-splitting schemes for bidomain formulations. To the best of our knowledge, this is the first time integration strategy specifically presented for these models, although the analysis of its theoretical properties is beyond the scope of this work. Finally, we investigate the structural and computational impact of introducing grounding boundary conditions into the bidomain formulation. In particular, we show that the grounding conditions remove the constant kernel of the extracellular operator, and we discuss how this modification affects the convergence of the linear solver and the overall computational cost.

\section{Modeling approaches for MEA FP computation}

In this section, we introduce the three models used to compute the FP in MEA simulations.
The first is based on the standard Bidomain model, which is commonly used to describe cardiac tissue electrophysiology.
The second is the full MEA model, which includes the interaction with the MEA device,
i.e., the grounding boundary conditions and the explicit effects of the electrodes on the tissue.
The third is the BIDO-G model, which incorporates only the grounding boundary conditions of the MEA model but disregards the effects of the electrodes on the tissue.
While the MEA model is the full model that includes the complete physical description, the other two can be considered reduced models.
{\color{black}Here, ``reduced'' refers to a physical simplification of the full MEA model (neglecting the electrode feedback and/or the grounding boundary conditions), and should not be confused with reduced--order modeling in the projection--based sense (e.g., POD or reduced basis methods), which is not employed in this work.}

{
Assuming that the thickness of the cell monolayer, usually denoted by $z_{\mathrm{thick}}$,
is small compared with its in--plane dimensions,
we represent the cardiac monolayer as a two--dimensional domain $\Omega \subset \mathbb{R}^2$.
In particular, we consider $\Omega$ to be a square domain of side length $L$.
We let $(0,T)$ denote the time interval, where $T>0$ is the final time. $\mathbf n$ denotes the outward normal.
We let $e_k \subset \Omega$ denote the two dimensional region occupied by the $k$--th recording electrode, for $k \in \{1, \dots, N_{\mathrm{el}} \}$.
The electrodes are assumed to be circular, with centers $x_k$ and radius $r$.}

Following the canonical description of cardiac electrophysiology,
the intra- and extracellular spaces are modeled as two superimposed continua
occupying the same domain $\Omega$.
The electrical state of the tissue is characterized by the intracellular and
extracellular potentials, $u_i$ and $u_e$, respectively.
The transmembrane potential
\begin{equation}
    v(\boldsymbol{x},t) = u_i(\boldsymbol{x},t) - u_e(\boldsymbol{x},t),
    \label{eq:tm_def}
\end{equation}
drives the ionic activity at the cellular level and couples
the two continua through the transmembrane ionic current
$I_{\mathrm{ion}}$, scaled by the membrane capacitance $C_m$
and the surface-to-volume ratio $\chi$ \cite{pavarino,sundnes}.

We employ $v$ and $u_e$ as the main unknowns, which is the typical choice
in the classical parabolic--elliptic (PE) formulation~\cite{Jæger2021,Jæger2022,Jæger2024}.

All models share the same initial conditions and ionic model,
which is abstractly described by the following system of ordinary
differential equations:
\begin{equation}
    \frac{d\boldsymbol{w}}{dt}
    = \boldsymbol{F}\left(v,\boldsymbol{w},\boldsymbol{c}\right),
    \qquad
    \frac{d\boldsymbol{c}}{dt}
    = \boldsymbol{G}\left(v,\boldsymbol{w},\boldsymbol{c}\right),
    \label{eq:ionic_model}
\end{equation}
where $\boldsymbol{w}$ and $\boldsymbol{c}$ denote the gating variables and the ionic concentrations, respectively.
The ionic current $I_{\mathrm{ion}}=I_{\mathrm{ion}}(v,\boldsymbol{w},\boldsymbol{c})$ depends on the transmembrane potential, the gating variables, and the ionic concentrations.

We denote the intra- and extracellular conductivity tensors by $D_i$ and $D_e$, respectively.
Differently from adult cardiac tissue, in hiPSC--CM tissues the anisotropy of the conductivity is not yet fully characterized,
and generally no preferential direction has been observed~\cite{BottiIGA}.
For this reason, we assume
\begin{equation}
    D_{\alpha}(\mathbf{x}) = \sigma_{\alpha} \mathbf{I},
    \qquad \alpha = i, e,
\end{equation}

{
We denote the boundary of $\Omega$ by $\partial\Omega$ and assume that it can be decomposed into an insulated part $\partial\Omega_N$ and a grounded part $\partial\Omega_D$.
For the intracellular potential $u_i=v+u_e$, we impose the electrical insulation condition on the whole boundary:
\begin{equation}
    \mathbf{n}^T D_i \nabla\left(v+u_e\right)=0
    \qquad \text{on } \partial\Omega\times(0,T).
\end{equation}

For the extracellular potential $u_e$, instead, we impose the grounding condition
\begin{equation}
    u_e=0
    \qquad \text{on } \partial\Omega_D\times(0,T),
\end{equation}
and the insulating condition
\begin{equation}
    \mathbf{n}^T D_e \nabla u_e =0
    \qquad \text{on } \partial\Omega_N\times(0,T).
\end{equation}
We recall that, as in the case of the Bidomain model, $\partial\Omega_D$ can be empty, corresponding to the case in which the entire boundary is insulated, i.e., $\partial\Omega=\partial\Omega_N$.
}

\subsection{The Bidomain model\label{sec:bido_model}}

In the PE formulation, the Bidomain equations read
\begin{subnumcases}{\label{eq:bido_formulation}}
	\chi  C_m \frac{\partial v}{\partial t}-\mathrm{div}\left(D_i \nabla v\right)-\mathrm{div}\left(D_i \nabla u_e\right)  = - I_{\mathrm{ion}}\left(v, \boldsymbol{w}, \boldsymbol{c}\right)   & \text{in} $\Omega \times\left(0, T\right)$ \label{eq:bido_strong_a}\\
	-\operatorname{div}\left(D_i \nabla v\right)-\operatorname{div}\left( \left(D_i  + D_e\right) \nabla u_e\right)=0 & \text {in} $\Omega \times\left(0, T\right)$ \label{eq:bido_strong_b}\\ 
	\dfrac{d\boldsymbol{w}}{dt} = \boldsymbol{F}\left(v, \boldsymbol{w}, \boldsymbol{c}\right) \qquad \dfrac{d\boldsymbol{c}}{dt} = \boldsymbol{G}\left(v, \boldsymbol{w}, \boldsymbol{c}\right) &  \text{in} $\Omega \times \left(0,T \right)$ \label{eq:bido_strong_c}
\end{subnumcases}
{With the Bidomain approach, we have $\partial\Omega=\partial\Omega_N$, i.e., the entire boundary is insulated.
We recall that, under these boundary conditions, the extracellular potential is defined only up to an additive constant, since only its gradient appears in the governing equations.
We follow the standard procedure to remove this indeterminacy by imposing a zero-mean condition:
\begin{equation}
    \int_{\Omega} u_e(\boldsymbol{x},t)\,\mathrm{d}\boldsymbol{x} = 0,
    \qquad t\in(0,T).
\end{equation}

The FP recorded at the $k$--th electrode at time $t$ is then approximated as
\begin{equation}
    U_{\mathrm{FP}}^k(t) \approx u_e(x_k,t).
\end{equation}
}

\subsection{The Cardiac MEA Model\label{sec:mea_model}}

The MEA model extends the standard Bidomain model by introducing
a coupling between the tissue electrophysiology and the MEA device.
The resulting MEA model reads
\begin{subnumcases}{\label{eq:mea_formulation}}
		\chi C_m \dfrac{\partial v}{\partial t} - \mathrm{div}\left( \mathrm{D}_i \nabla v \right) - \mathrm{div}\left( \mathrm{D}_i \nabla u_e \right)  = - I_{ion} & in $\Omega \times \left(0,T \right)$ \label{eq:mea_strong_a}\\
		- \mathrm{div}\left( \mathrm{D}_i \nabla v \right) - \mathrm{div}\left( \left(\mathrm{D}_i + \mathrm{D}_e \right) \nabla u_e \right) = \frac{1}{z_{\rm{thick}}} \sum_{e_k} \frac{I^k}{\left|e_k\right|} \chi_{e_k} & in $\Omega \times \left(0,T \right)$ \label{eq:mea_strong_b}\\
		\frac{dI^k}{dt}+\frac{I^k}{\tau}=\frac{C_{el}}{\tau} \frac{dU^k}{dt}    \qquad U^k=\frac{1}{\left|e_k\right|} \int_{e_k} u_e \mathrm{d}e_k, &   in $e_k \times \left(0,T \right)$ \label{eq:mea_strong_c}\\
		\dfrac{d\boldsymbol{w}}{dt} = \boldsymbol{F}\left(v, \boldsymbol{w}, \boldsymbol{c}\right)0 \qquad \dfrac{d\boldsymbol{c}}{dt} = \boldsymbol{G}\left(v, \boldsymbol{w}, \boldsymbol{c}\right) & in $\Omega \times \left(0,T \right)$ \label{eq:mea_strong_d}
	\end{subnumcases}
With respect to the Bidomain model, there are three main differences.

The first is the term accounting for the electrode--tissue interaction, which acts as a time-dependent source term in~\eqref{eq:mea_strong_b}.

The second is an additional set of ODEs~\eqref{eq:mea_strong_c}, one for each electrode, describing the evolution of the current $I_k$ at each electrode and defining the corresponding source term in~\eqref{eq:mea_strong_b}.

The third difference concerns the boundary conditions: three sides of the boundary are grounded, namely the top, bottom, and left sides in our setting.
We observe that the grounding conditions remove the indeterminacy in $u_e$, which is now uniquely defined without the need to impose an additional zero-mean condition.

$U^k$ denotes the average extracellular potential over the $k$-th
electrode surface, $C_{\mathrm{el}}$ is the electrode capacitance, and
$\tau = (R_i + R_{\mathrm{el}}) C_{\mathrm{el}}$ is the characteristic time
constant of the electrode circuit.

The FP recorded by the $k$--th electrode is then given by
\begin{equation}
    U_{\mathrm{FP}}^k(t) = R_i I^k(t).
    \label{eq:mea_fp}
\end{equation}
Here, $U_{\mathrm{FP}}^k$ represents the quantity actually measured by the MEA device.

\subsection{Bidomain model with grounding boundary conditions}
\label{sec:bido_bc_model}

Under the assumption that the effect of the electrode dynamics on the electrical propagation in the tissue is negligible,
the source term in equation~\eqref{eq:mea_strong_b} can be neglected.
We refer to the resulting model as BIDO-G (grounded Bidomain), which reads
\begin{subnumcases}{\label{eq:bidog_formulation}}
		\chi C_m \dfrac{\partial v}{\partial t} - \mathrm{div}\left( \mathrm{D}_i \nabla v \right) - \mathrm{div}\left( \mathrm{D}_i \nabla u_e \right)  = - I_{ion} & in $\Omega \times \left(0,T \right)$ \label{eq:bidog_strong_a}\\
		- \mathrm{div}\left( \mathrm{D}_i \nabla v \right) - \mathrm{div}\left( \left(\mathrm{D}_i + \mathrm{D}_e \right) \nabla u_e \right) = 0 & in $\Omega \times \left(0,T \right)$ \label{eq:bidog_strong_b}\\
		\dfrac{d\boldsymbol{w}}{dt} = \boldsymbol{F}\left(v, \boldsymbol{w}, \boldsymbol{c}\right) \qquad \dfrac{d\boldsymbol{c}}{dt} = \boldsymbol{G}\left(v, \boldsymbol{w}, \boldsymbol{c}\right) & in $\Omega \times \left(0,T \right)$ \label{eq:bidog_strong_d}
	\end{subnumcases}

Thus, the BIDO-G model retains the same governing equations as the classical Bidomain model~\eqref{eq:bido_formulation}, but is complemented by the grounding boundary conditions introduced in the MEA formulation. In our setting, the top, bottom, and left sides of the square domain are grounded.
As for the MEA model, these boundary conditions remove the indeterminacy in $u_e$.

The removal of the electrode--tissue interaction term allows us to decouple the classical Bidomain equations from the system of ODEs describing the electrode currents. In particular, the BIDO-G model is solved independently of the electrode dynamics.

Once the extracellular potential $u_e$ has been computed, the contribution associated with each electrode is evaluated a posteriori. For the $k$--th electrode, we first define the averaged extracellular potential
\begin{equation}
    U^k(t)
    =
    \frac{1}{|e_k|}
    \int_{e_k} u_e(\boldsymbol{x},t)\,\mathrm{d}e_k.
\end{equation}
The corresponding electrode current is then obtained by solving
\begin{equation}
    \frac{d I^k}{dt}
    +
    \frac{I^k}{\tau}
    =
    \frac{C_{\mathrm{el}}}{\tau}
    \frac{d U^k}{dt},
    \qquad
    k \in \{1,\ldots,N_{\mathrm{el}} \}.
\end{equation}
Finally, the FP recorded by the $k$--th electrode is computed as
\begin{equation}
    U_{\mathrm{FP}}^k(t)
    =
    R_i I^k(t).
\end{equation}

Therefore, the computation of the FPs is performed entirely as a post-processing step on the previously computed extracellular potential.

\subsection{Ionic model}

At the cellular level, membrane dynamics is described by a system of nonlinear ordinary differential equations accounting for transmembrane ionic currents, gating kinetics, and intracellular ionic concentrations. The ionic model provides the reaction term of the coupled tissue–cell problem and determines the action potential morphology, automaticity, and restitution properties of the simulated cells.

Several ionic models have been proposed for hiPSC--CMs, including ventricular-like formulations \cite{Paci2018, Kernik, Koivumaki_hiPSC, Simone2026} and more recent atrial-specific models \cite{Botti2024}. In this work, simulations are primarily performed using the ventricular-like Paci2020 hiPSC--CM model \cite{Paci2020}.

The proposed tissue formulation and computational framework are not restricted to a specific ionic description.
The Paci2020 model represents an updated and extended version of previous hiPSC--CM formulations and reproduces key electrophysiological features of ventricular--like hiPSC--derived cardiomyocytes, including spontaneous automaticity, calcium handling dynamics, and stimulus-driven responses.

From a mathematical viewpoint, the ionic dynamics can be written in the general form of \eqref{eq:mea_strong_d}. The total membrane ionic current reads
\[
I_{\mathrm{ion}}(v,\boldsymbol{w},\boldsymbol{c}) = \sum_k I_k(v,\boldsymbol{w},\boldsymbol{c}),
\]
where the sum runs over all modeled transmembrane currents.

The Paci2020 model includes 13 membrane currents and 23 state variables, consisting of:
\begin{itemize}
	\item the transmembrane potential $v$,
	\item three intracellular ionic concentrations ($Na_i$, $Ca_i$, $Ca_{SR}$),
	\item sixteen gating variables associated with voltage- and concentration-dependent membrane currents,
	\item three additional state variables ($RyR_o$, $RyR_c$, $RyR_a$) describing activation, inactivation, and adaptation probabilities of the ryanodine receptor channels governing Sarcoplasmic Reticulum Calcium release.
\end{itemize}

Parameter variability can be incorporated to account for cell-to-cell phenotypic differences, enabling the generation of heterogeneous hiPSC--CM populations when required by the application \cite{Botti_MEA}.

{
\subsection{Bidomain and BIDO-G Models as Surrogate MEA Models}

The MEA model describes the full dynamics and the interaction between the MEA device and the cardiac monolayer.
However, each simulation depends on the specific geometry of the device, in particular on the number, location, size, and shape of the recording electrodes.
Therefore, simulating different MEA configurations require performing a new simulation for each configuration, which can become computationally expensive.

The use of the Bidomain model is instead based on two physical approximations: \textit{(i)} the grounding conditions associated with the MEA device are neglected, and \textit{(ii)} the FPs are approximated by the values of the extracellular potential at the centers of the recording electrodes.
A major advantage of this approach is that the FP evaluation is completely decoupled from the simulation of the electrical propagation.
Therefore, a single Bidomain simulation can be used to evaluate different MEA configurations.

The BIDO-G model, instead, accounts for the effect of the grounding boundary conditions on the electrical propagation, while neglecting the feedback of the recording electrodes on the tissue.
This approximation is motivated by the fact that MEA devices are designed to minimize their influence on the electrical propagation.
The FPs can then be computed a posteriori by solving the electrode dynamics using the extracellular potential averaged over the electrode surfaces.
In this sense, BIDO-G represents a physical simplification of the full MEA model, and we therefore consider it as a surrogate MEA formulation.

The BIDO-G model presents two main practical advantages.
First, it can be implemented in any standard Bidomain software by modifying only the boundary conditions,
without introducing the feedback of the electrode dynamics on the electrical propagation.
Second, since the electrical propagation is decoupled from the electrode dynamics, different MEA configurations can be evaluated from a single simulation based on BIDO-G model.}

\section{Numerical methods in space and time}
\label{sec:numerical_methods}

The numerical approximation of the bidomain-based models introduced in the previous sections is carried out by combining a finite element discretization in space with an operator-splitting strategy in time. The same numerical framework is adopted for all three models in order to enable a fair comparison in terms of accuracy and computational efficiency.

\subsection{Spatial discretization}
\label{sec:space_discretization}

We introduce a uniform structured mesh with $n_e$ elements along each side of the square domain $\Omega$. The mesh size is therefore given by $h=L/n_e$, and the total number of mesh vertices is
\[
n_t=(n_e+1)^2.
\]
{We consider bilinear (Q1) finite elements on quadrilateral cells, so that each mesh vertex corresponds to a nodal degree of freedom. The use of first-order elements limits the number of degrees of freedom and therefore the computational cost, while providing the spatial accuracy required for the simulations considered in this work. Higher-order elements could increase the spatial approximation accuracy, but would also result in a larger number of degrees of freedom and higher computational cost.}

{

\paragraph{Ionic current interpolation}
The ionic current term is treated using the Ionic Current Interpolation (ICI) approach~\cite{Pathmanathan2011}. The ionic model variables are stored at the mesh nodes and the ionic currents are first evaluated at the nodal degrees of freedom. These nodal values are then interpolated within each finite element for the evaluation of the ionic contribution to the variational formulation. In the present implementation, the resulting ionic current term is assembled using the lumped mass matrix, yielding the contribution $\mathbf{M}^L\mathbf{I}_{\mathrm{ion}}$ in the semi-discrete formulation~\eqref{eq:mea_semidiscrete_a}. This approach avoids evaluating the complete ionic model at the quadrature points and is therefore substantially less computationally demanding than the State Variable Interpolation (SVI) approach, in which the ionic state variables are first interpolated to the quadrature points and the ionic currents are subsequently evaluated there~\cite{Pathmanathan2011}. The same ICI treatment is used consistently for all three formulations considered in this work.
}

Let $\{\varphi_\ell\}_{\ell=1}^{n_t}$ denote the associated nodal basis functions. For example, the finite element approximations of the extracellular and transmembrane potentials are written as
\[
u_{e,h}(\mathbf{x},t)=\sum_{\ell=1}^{n_t} u_{e,\ell}(t)\,\varphi_\ell(\mathbf{x}),
\qquad
v_h(\mathbf{x},t)=\sum_{\ell=1}^{n_t} v_{\ell}(t)\,\varphi_\ell(\mathbf{x}).
\]
The corresponding time-dependent vectors of degrees of freedom are denoted by $\mathbf{u}_e(t)$ and $\mathbf{v}(t)$. In particular, $u_{e,\ell}(t)$, i.e. the $\ell$-th entry of $\mathbf{u}_e(t)$, represents the value of $u_{e,h}$ at the $\ell$-th mesh node.

The following matrices are introduced:
\begin{align}
\mathbf{M}_{\ell m}
&=
\int_\Omega \varphi_\ell \varphi_m \, dx,
\\
\mathbf{K}^{\alpha}_{\ell m}
&=
\int_\Omega D_\alpha \nabla \varphi_\ell \cdot \nabla \varphi_m \, dx,
\qquad \alpha \in \{i,e\},
\\
\mathbf{M}^{(k)}_{\ell m}
&=
\int_\Omega \varphi_\ell \varphi_m \,\chi_{e_k} \, dx,
\qquad k \in \{1,\dots,N_{\mathrm{el}} \}.
\end{align}
Here $\chi_{e_k}$ denotes the characteristic function of the electrode region $e_k$. In addition, we denote by $\mathbf{M}^L$ the lumped mass matrix associated with $\mathbf{M}$.

\paragraph{Semi-discrete MEA formulation}
After spatial discretization, equations~\eqref{eq:mea_strong_a}--\eqref{eq:mea_strong_b} yield the following semi-discrete system for the vectors $\mathbf{v}(t)$ and $\mathbf{u}_e(t)$:
\begin{subequations}\label{eq:mea_semidiscrete}
\begin{align}
\chi C_m \mathbf{M}\,\dot{\mathbf{v}}(t)
+ \mathbf{K}^i \mathbf{v}(t)
+ \mathbf{K}^i \mathbf{u}_e(t)
&=
-\,\mathbf{M}^L\,\mathbf{I}_{\mathrm{ion}}\!\left(\mathbf{v}(t),\mathbf{w}(t),\mathbf{c}(t)\right),
\label{eq:mea_semidiscrete_a}
\\
\mathbf{K}^i \mathbf{v}(t)
+ \left(\mathbf{K}^i+\mathbf{K}^e\right)\mathbf{u}_e(t)
&=
\frac{1}{z_{\mathrm{thick}}}
\sum_{k=1}^{N_{\mathrm{el}}}
\frac{I^k(t)}{|e_k|}
\,\mathbf{M}^{(k)}\mathbf{1},
\label{eq:mea_semidiscrete_b}
\end{align}
\end{subequations}
where $\mathbf{I}_{\mathrm{ion}}$ collects the nodal values of $I_{\mathrm{ion}}$.

\paragraph{Ionic variables}
The gating variables and ionic concentrations are approximated nodally. For each mesh node $\ell=1,\dots,n_t$, their evolution is governed by
\begin{equation}
\dot{\mathbf{w}}_\ell
=
\mathbf{F}\!\left(v_\ell,\mathbf{w}_\ell,\mathbf{c}_\ell\right),
\qquad
\dot{\mathbf{c}}_\ell
=
\mathbf{G}\!\left(v_\ell,\mathbf{w}_\ell,\mathbf{c}_\ell\right).
\label{eq:mea_ionic_nodal}
\end{equation}

\paragraph{Electrode measurement operator and electrode ODEs}
{
Finally, the electrode potential is obtained through a measurement operator acting on the computed extracellular potential.
Since each electrode region $e_k$ is strictly contained in the interior of $\Omega$ and does not intersect the grounded boundary $\partial \Omega_D$, the strongly imposed Dirichlet conditions do not affect the partition-ofunity property of the finite element basis on $e_k$. Hence, $\sum_{\ell} \varphi_{\ell}=1$ on $e_k$, which yields the following discrete representation. Consistently with the characteristic-function representation, we define}
{
\begin{equation}
U^k(t)
=
\frac{1}{|e_k|}
\int_\Omega u_{e,h}(\mathbf{x},t)\,\chi_{e_k}(\mathbf{x})\,dx
=
\frac{1}{|e_k|}\,\mathbf{1}^T \mathbf{M}^{(k)} \mathbf{u}_e(t),
\qquad k \in \{1,\dots,N_{\mathrm{el}} \}.
\label{eq:mea_Uk_discrete}
\end{equation}
The electrode currents satisfy a system of $N_{\mathrm{el}}$ ordinary differential equations coupled to the quantities $U^k$, namely
\begin{equation}
\frac{d I^k}{dt}+\frac{1}{\tau} I^k
=
\frac{C_{\mathrm{el}}}{\tau}\,\frac{d U^k}{dt},
\qquad k \in \{1,\dots,N_{\mathrm{el}} \}.
\label{eq:mea_el_ode}
\end{equation}
}

\subsection{Operator splitting and time integration scheme}
\label{sec:operator_splitting}
{All models are integrated in time by means of a Godunov--type operator--splitting scheme~\cite{sundnes}. This first--order fractional--step method is applied to the semi--discrete systems introduced in Section~\ref{sec:space_discretization} and separates the reaction, diffusion, and elliptic subproblems, thereby reducing the complexity of the coupled PDE--ODE system \cite{Sundnes2005, Spiteri2016}.
}

Let $[t_n,t_{n+1}]$ be a generic time interval, with $\Delta t=t_{n+1}-t_n$. Given the discrete solution at time $t_n$, the update to time $t_{n+1}$ is performed through the following steps.

\paragraph{Step 1: Reaction step}
Given $\mathbf{v}^n$, $\mathbf{w}^n$, and $\mathbf{c}^n$, the ionic variables are advanced locally in time by solving, at each mesh node $\ell=1,\dots,n_t$,
\begin{equation}
\dot{\mathbf{w}}_\ell
=
\mathbf{F}\!\left(v_\ell,\mathbf{w}_\ell,\mathbf{c}_\ell\right),
\qquad
\dot{\mathbf{c}}_\ell
=
\mathbf{G}\!\left(v_\ell,\mathbf{w}_\ell,\mathbf{c}_\ell\right),
\label{eq:godunov_step1}
\end{equation}
with $v_\ell$ kept fixed over the interval $[t_n,t_{n+1}]$. This step yields the updated ionic states $\mathbf{w}^{n+1}$ and $\mathbf{c}^{n+1}$, together with the nodal ionic current vector
\[
\mathbf{I}_{\mathrm{ion}}^{n+1}
=
\mathbf{I}_{\mathrm{ion}}\!\left(\mathbf{v}^n,\mathbf{w}^{n+1},\mathbf{c}^{n+1}\right).
\]
{
	In every proposed formulation, time integration is performed using a semi--implicit backward Euler scheme for the PDEs. 
	The ionic ODE system is advanced explicitly by combining a Rush--Larsen update for the membrane gating variables \cite{Coudier_RL,Giacomo} with a forward Euler discretization for the remaining state variables, i.e. for Sarcoplasmic Reticulum gating variables and ionic concentrations.
	All other ionic state variables are updated using a standard explicit Euler step.
	This strategy improves numerical stability for stiff gating dynamics while preserving the efficiency of an explicit treatment of the ionic system.
}

\paragraph{Step 2: Parabolic step}
The transmembrane potential is then updated by solving
\begin{equation}
\chi C_m \mathbf{M}\,\frac{\mathbf{v}^{n+1}-\mathbf{v}^n}{\Delta t}
+ \mathbf{K}^i \mathbf{v}^{n+1}
+ \mathbf{K}^i \mathbf{u}_e^n
=
-\,\mathbf{M}^L \mathbf{I}_{\mathrm{ion}}^{n+1}.
\label{eq:godunov_step2}
\end{equation}
Here the extracellular potential is kept fixed at the previous time level.

\paragraph{Step 3: Elliptic step for the extracellular potential}
Once $\mathbf{v}^{n+1}$ has been computed, the extracellular potential is obtained by solving an elliptic problem whose form depends on the model under consideration.

For the Bidomain and BIDO-G models, $\mathbf{u}_e^{n+1}$ is computed from
\begin{equation}
\mathbf{K}^i \mathbf{v}^{n+1}
+
\left(\mathbf{K}^i+\mathbf{K}^e\right)\mathbf{u}_e^{n+1}
=
\mathbf{0}.
\label{eq:godunov_step3_bido}
\end{equation}

For the MEA model, the electrode source term leads instead to
\begin{equation}
\mathbf{K}^i \mathbf{v}^{n+1}
+
\left(\mathbf{K}^i+\mathbf{K}^e\right)\mathbf{u}_e^{n+1}
=
\frac{1}{z_{\mathrm{thick}}}
\sum_{k=1}^{N_{\mathrm{el}}}
\frac{I^{k,n}}{|e_k|}
\,\mathbf{M}^{(k)}\mathbf{1}.
\label{eq:godunov_step3_mea}
\end{equation}

\paragraph{Step 4: Electrode dynamics (MEA model only)}
For the MEA model, the electrode currents are finally updated by integrating
\begin{equation}
\frac{d I^k}{dt}+\frac{1}{\tau}I^k
=
\frac{C_{\mathrm{el}}}{\tau}\frac{d U^k}{dt},
\qquad
U^k(t)
=
\frac{1}{|e_k|}\,\mathbf{1}^T \mathbf{M}^{(k)} \mathbf{u}_e(t),
\qquad k \in \{1,\dots,N_{\mathrm{el}} \},
\label{eq:godunov_step4}
\end{equation}
over the interval $[t_n,t_{n+1}]$, using the updated extracellular potential $\mathbf{u}_e^{n+1}$.

\subsection{Algebraic properties}
\label{sec:algebraic_properties}

Following the description in the previous subsection, two linear systems have to be solved at each time step.
The first one determines the transmembrane potential:
\begin{equation}
\left(
\chi C_m \frac{1}{\Delta t}\mathbf{M}
+
\mathbf{K}_i
\right)\mathbf{v}^{n+1}
=
-\mathbf{K}_i \mathbf{u}_e^{n}
-\mathbf{M}^L \mathbf{I}_{\mathrm{ion}}^{n+1}
+
\chi C_m \frac{1}{\Delta t}\mathbf{M}\mathbf{v}^{n},
\label{eq:parabolic_linear_system}
\end{equation}
while the second one determines the extracellular potential:
\begin{equation}
\left(\mathbf{K}_i+\mathbf{K}_e\right)\mathbf{u}_e^{n+1}
=
-\mathbf{K}_i \mathbf{v}^{n+1}
+
\frac{1}{z_{\mathrm{thick}}}
\sum_{k=1}^{N_{\mathrm{el}}}
\frac{I^{k,n}}{|e_k|}
\,\mathbf{M}^{(k)}\mathbf{1}.
\label{eq:elliptic_bido}
\end{equation}
The solution of these two linear systems represents the major computational cost in MEA, as well as in Bidomain, simulations.

{
The matrix in~\eqref{eq:parabolic_linear_system} arises from a diffusion operator combined with the mass matrix resulting from the time discretization of the equation for the transmembrane potential.
The resulting matrix is symmetric and positive definite.
In Bidomain simulations, this linear system can be solved using either direct solvers, particularly in two-dimensional problems, or iterative methods such as CG.
{\color{black}In all the simulations reported here, this system is solved in all three models with a Cholesky factorization computed once and reused at every time step.}

The main difference among the three models arises from the solution of~\eqref{eq:elliptic_bido}.
In the case of the classical Bidomain model, the system matrix is symmetric and positive semidefinite due to the insulating boundary conditions, with the constant functions forming its kernel.
In contrast, for the MEA and BIDO-G models, the grounding boundary conditions remove this kernel, and the resulting matrix is symmetric and positive definite.
This represents a major algebraic difference introduced by the grounding boundary conditions.

For the classical Bidomain model, the singular elliptic problem can be solved iteratively by CG, provided that the constant kernel is appropriately handled,
and the zero-mean condition is subsequently enforced to uniquely determine the extracellular potential.
Alternatively, the zero-mean constraint can be incorporated directly into the linear system, for instance through a Lagrange multiplier formulation.
However, this modifies the algebraic structure of the problem removing the positive definiteness of the system.

For the MEA and BIDO-G models, instead, the grounding boundary conditions remove the singularity of the matrix in the computation of  extracellular potential.
The resulting system matrix is symmetric and positive definite and, since it does not change in time, a Cholesky factorization can be computed once and reused throughout the simulation.
In the two-dimensional setting considered here, the resulting elliptic systems are sufficiently small for this stored direct factorization to be computationally effective.}

\section{Numerical comparison}

In this section, we compare the full MEA model with the two simplified models, namely the Bidomain and BIDO-G formulations, in which the  FP
is computed as a postprocessed quantity from the standard Bidomain model.
We recall that BIDO-G is the Bidomain model equipped with a boundary condition enforcing a grounded extracellular potential.

The main goal of this comparison is twofold. On the one hand, we assess the importance of the feedback of the electrode electric current on the tissue dynamics within the full MEA framework. On the other hand, we evaluate the extent to which the solution of the ODEs associated with the FP
contributes to the overall computational cost.

In doing so, we further assess several additional quantities of numerical and physical relevance.
\begin{itemize}
\item We analyze the impact of spatial resolution on the AP upstroke and on the conduction velocity.
\item We quantify the difference between the averaged electrode potential, namely the FP, and the extracellular potential $u_e$ evaluated at the center of the corresponding electrode. These two quantities are often assumed to be comparable, with one serving as an approximation of the other.
\item We measure the simulation time of the different models.
\end{itemize}

In our simulations, the time-step size is set to $\Delta t = \, 0.1 \mathrm{ms}$, while we consider different mesh resolutions with $n_e = \{100, 200, 300, 400, 500, 600\}$ elements in each direction, and the corresponding mesh sizes $h$.

The physical and model parameters defining the tissue conductivities, membrane properties, and electrode characteristics are reported in Table~\ref{table_values}.

For the simulations, we employ the Octave/Matlab code \texttt{SimpleMatlabEP}, which is available in the public repository available at the following link \href{https://github.com/bottiso/MEA.git}{https://github.com/bottiso/MEA.git}. The implementation exploits MATLAB vectorization both for the assembly of the finite element matrices and for the solution of the ionic models at each time step. This ensures a compact yet efficient implementation.

\begin{table}
	\caption{Values of the parameters used in the simulations. Tissue parameters are taken from the literature \cite{pavarino, Pezzuto2016, chi}, as well as electrode parameters are taken from the {\color{black}original} modeling paper \cite{Moulin, Coudier_RL}.}
	\begin{tabular}{l|l|l}
		\hline
		\textbf{Parameter} & \textbf{Symbol} & \textbf{Value} \\
		\hline
		Rate of membrane surface per volume& $\chi$ & {\color{black}$987.109 \, \mathrm{cm}^{-1}$} \\
		Membrane specific capacitance & $C_m$ & $1 \mu\mathrm{~F} \mathrm{~cm}^{-2}$ \\
		Intracellular conductivity & $\sigma_i$ & $7.875\cdot 10^{-2} \mathrm{~mS} \mathrm{~cm}^{-1}$ \\
		Extracellular conductivity & $\sigma_e$ & $3.375\cdot 10^{-1} \mathrm{~mS} \mathrm{~cm}^{-1}$ \\
		Electrodes capacitance & $C_{\mathrm{el}}$ & $10^{-10} \mathrm{~F}$ \\
		Electrodes ground resistance & $R_i$ & $10^9  \,\Omega$ \\
		Electrodes internal resistance & $R_{\mathrm{el}}$ & $10^6 \, \Omega$ \\
		$z$ thickness & $z_{\text {thick }}$ & $10^{-4} \mathrm{~cm}$ \\
		\hline
	\end{tabular}
\label{table_values}
\end{table}

\subsection{Mesh effects}

\begin{figure}
	\centering
	\includegraphics[width=\textwidth]{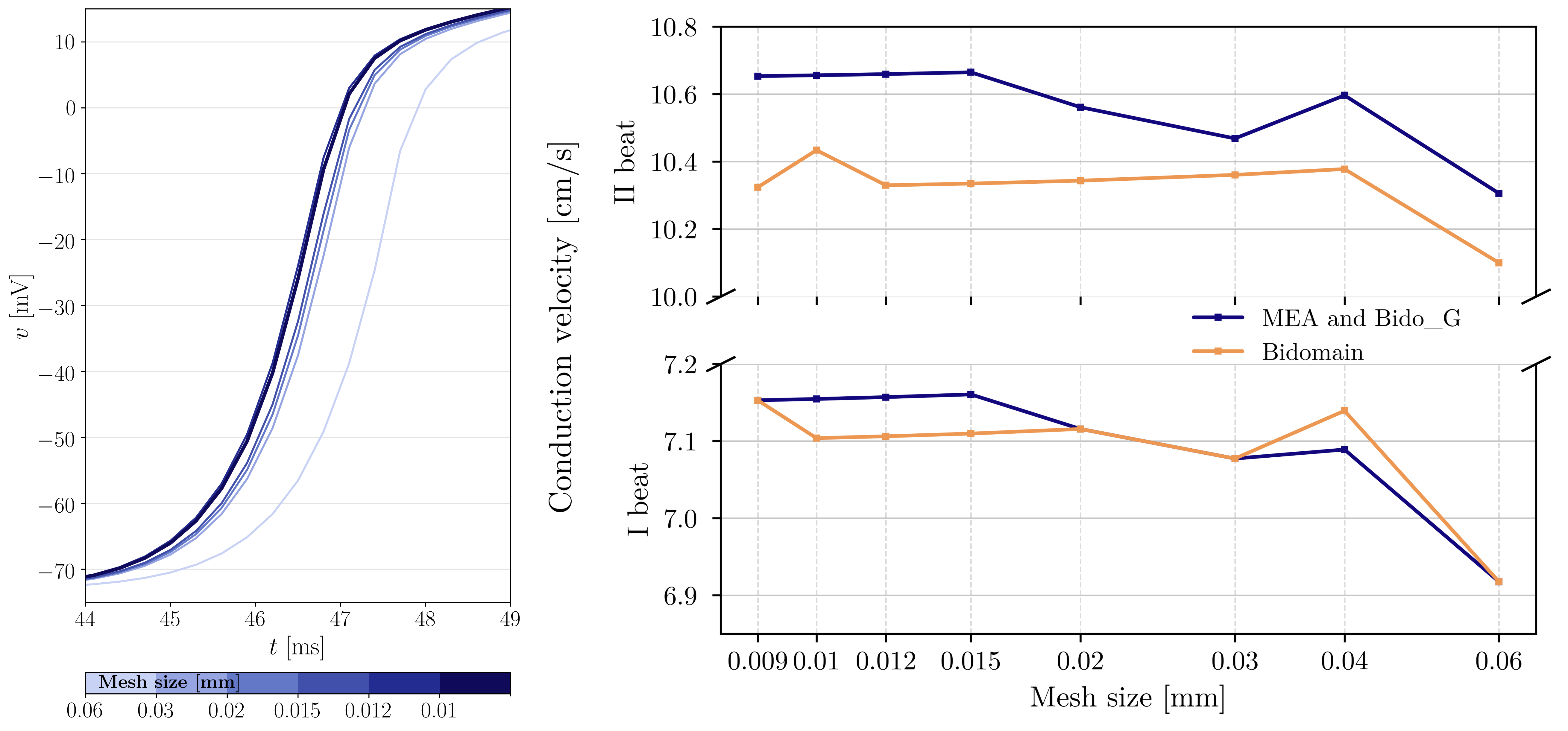}
	\caption{Left: AP at a representative point for different mesh resolutions. 
		Right: conduction velocity for the first and second beat as a function of the mesh resolution.}
	\label{cv}
\end{figure}

First, we investigate the effect of the spatial discretization on the AP at a representative point in the tissue and on the computed conduction velocity. 
The AP recorded at a selected location is shown in the left panel of Figure~\ref{cv}. 

As in classical Bidomain and Monodomain simulations, the spatial resolution plays a crucial role in accurately capturing the fast depolarization phase of the AP (upstroke). 
This phase is characterized by a steep voltage gradient both in time and space, and therefore requires a sufficiently fine mesh to avoid artificial smoothing and propagation delays.
By visual inspection, at least $n_e = 400$ elements per direction are required to obtain a satisfactory resolution of the upstroke and a stable estimate of the conduction velocity.

The right panel of Figure~\ref{cv} reports the conduction velocity. 
Two curves are shown, corresponding to the first and second beat (the electrophysiological model exhibits spontaneous repetitive activity). 
If the mesh is not sufficiently fine, the conduction velocity is systematically underestimated. 
This confirms that spatial resolution has a direct impact not only on the {AP}
morphology but also on wave propagation properties.

\subsection{{Assessment of the Extracellular Potential as a Surrogate of the FP}}

\begin{figure}[t!]
\includegraphics[width=\textwidth]{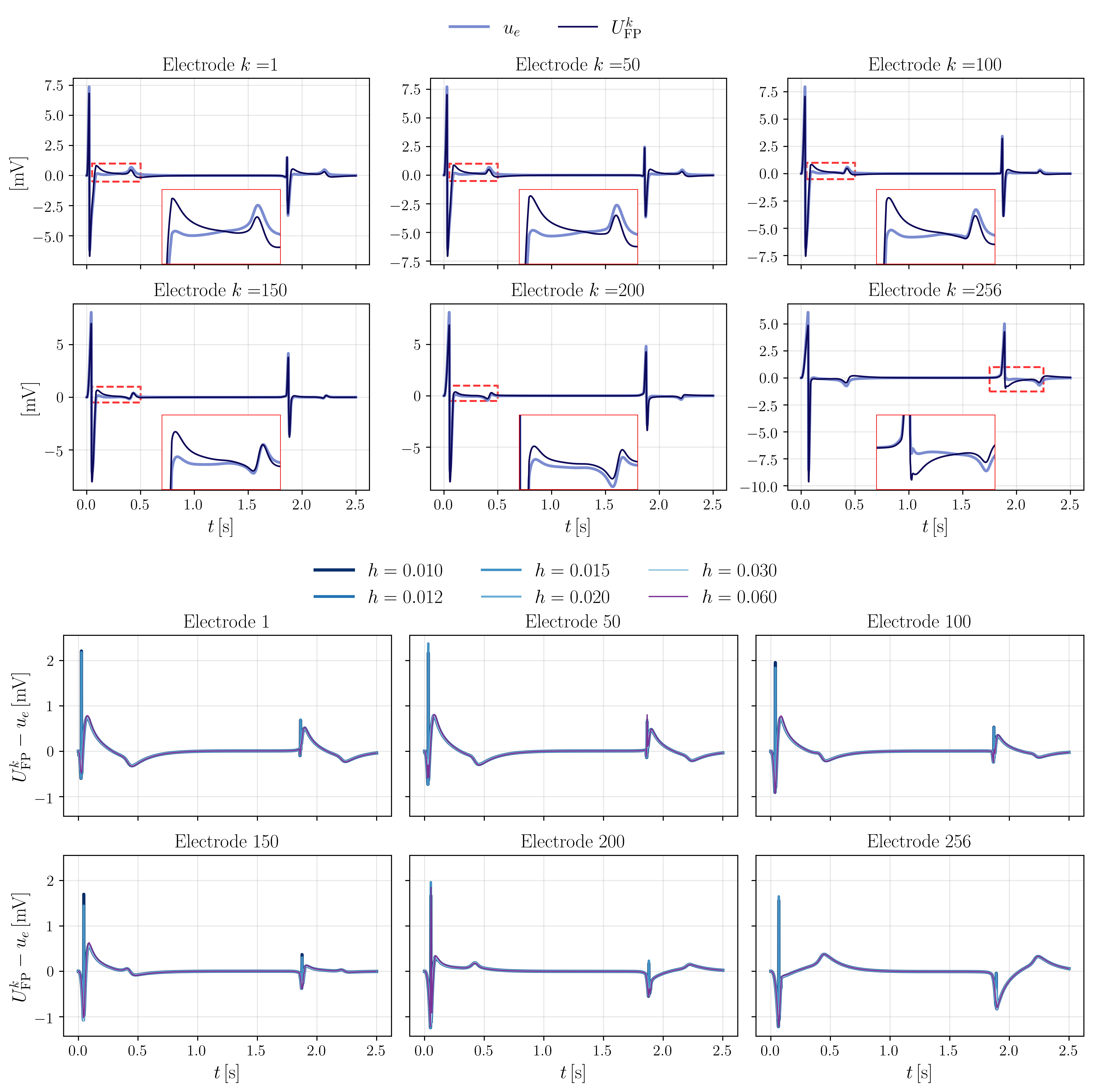}
\caption{Qualitative comparison when considering the MEA model with 256 electrodes. On the top: the qualitative comparison between the FP in some electrodes and the extracellular potential $u_e$ in the nearest point to the center of the electrode. 6 different electrodes are considered as an example, in non correlated spatial position. On the bottom the point-wise error (with sign) at the varying of the different mesh sizes, which does not impact the difference.}
\label{FP_vs_ue}
\end{figure}

After having compared the models in terms of mesh dependence, we now quantify the difference between the averaged electrode potential and the extracellular potential evaluated at the electrode location.
These two quantities are frequently assumed to be comparable in practical applications, with $u_e$ often used as a surrogate of the FP.
Figure~\ref{FP_vs_ue} reports a qualitative and quantitative comparison obtained with the fully coupled MEA model with 256 electrodes.

The upper panel shows the FP $U_{\mathrm{FP}}^k$ and the extracellular potential $u_e$ evaluated at the mesh node closest to the center of the corresponding electrode, for six representative electrodes located at non-correlated spatial positions.
Globally, the two signals exhibit a similar long-time periodic behavior, as expected since both are driven by the same propagating wave.
However, within each beat, significant discrepancies arise.
The difference is not limited to a scaling effect during the depolarization phase: although the upstroke amplitude is visibly affected, discrepancies also persist during repolarization and in the T-wave region.
Moreover, the morphology of the signals differs, leading to variations in slope and curvature.
These discrepancies are not a transient numerical artifact confined to the first beat.
They persist in subsequent beats and are observed for all electrodes, independently of their spatial location.
This indicates that the difference between $U_{\mathrm{FP}}^k$ and $u_e$ is intrinsic to the coupled electrode–tissue dynamics and not related to spatial discretization effects.

The lower panel of Figure~\ref{FP_vs_ue} reports the signed pointwise difference between the two signals for different mesh resolutions.
The magnitude of the discrepancy does not significantly depend on the mesh size, confirming that it is not a spatial discretization error.
Quantitatively, the error can reach $\pm 2$ millivolts depending on the time instant.
It is larger during the fast depolarization phase, particularly for the first beat, while during subsequent beats the error associated with the T-wave becomes of comparable magnitude.
These observations have practical implications.
Many electrophysiological biomarkers are defined in terms of first- or second-order temporal derivatives of the recorded signal.
Even moderate differences in amplitude or morphology may therefore induce non-negligible variations in derived quantities such as upstroke velocity, repolarization time, or curvature-based indicators.
Since the results shown in Figure~\ref{FP_vs_ue} are obtained from the fully coupled MEA model—where $U_{\mathrm{FP}}^k$ is computed as a state variable of the system—they provide a consistent reference.

The comparison demonstrates that the extracellular potential $u_e$ at the electrode center cannot be regarded as an approximation of the FP.
In particular, the FP is not a simple spatial average of $u_e$, but the outcome of the dynamic coupling between tissue and electrode circuit.

\subsection{Models comparison}

\begin{figure}[t!]
	\centering
	\includegraphics[width=\textwidth]{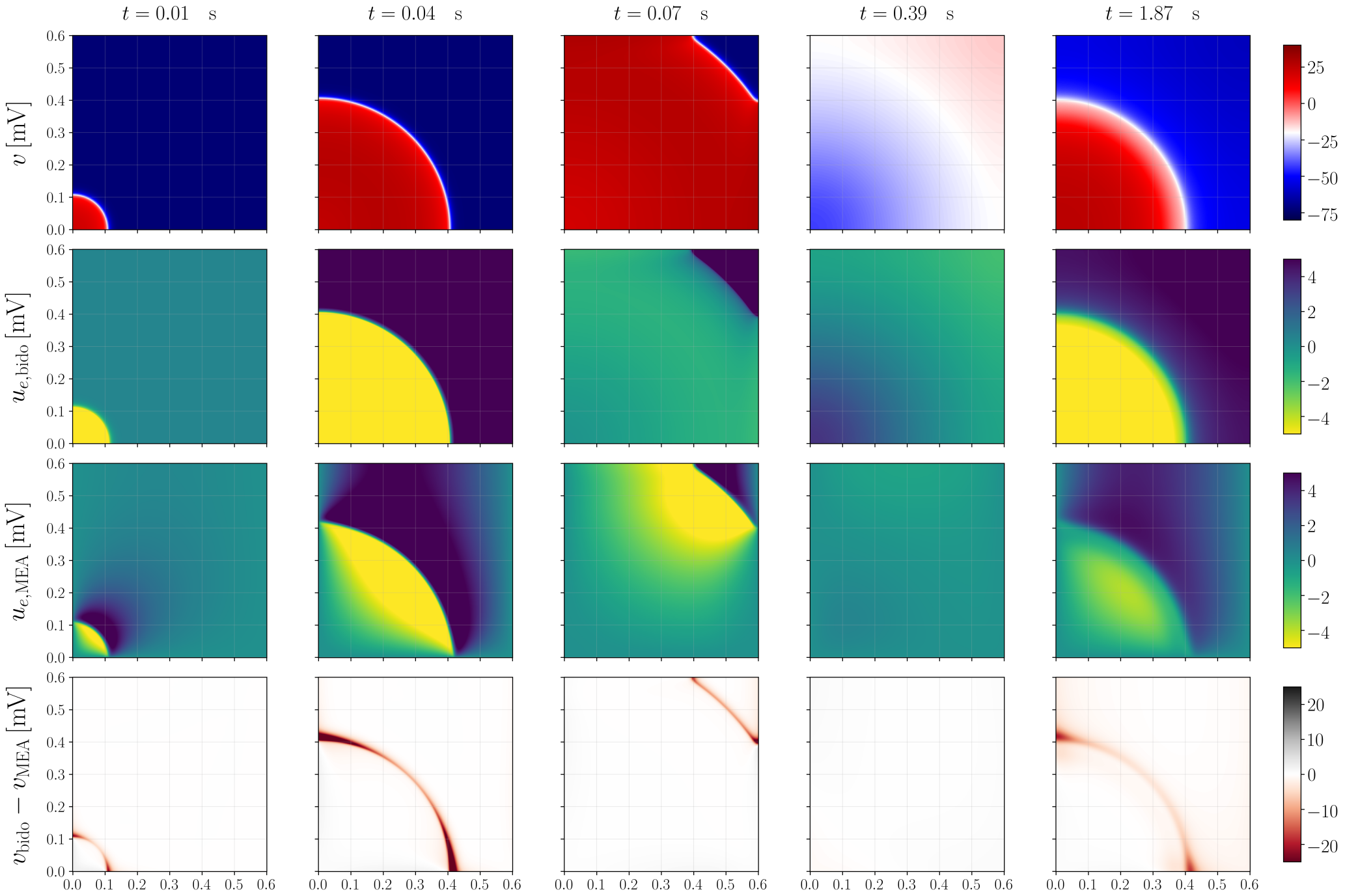}
	\caption{Comparison of the spatial distribution at different representative time-steps of the AP (first row), and  of the extracellular potential for the different models  (second and third rows). The last row shows a quantitative comparison of the model representing the point-wise difference of the extracellular potentials.}
	\label{2D}
\end{figure}

{
The major differences between the full MEA model and the simplified formulations are illustrated in Figure~\ref{2D}. 
In particular, the spatial distribution of the extracellular potential shows visible discrepancies in correspondence with the propagation front, where the feedback of the electrode currents plays a non-negligible role. 
While the simplified models provide a qualitatively similar global behavior, local differences emerge in the proximity
of the measurement sites, highlighting the impact of the coupled electrode dynamics.
}

\begin{figure}[t!]
	\includegraphics[width=\textwidth]{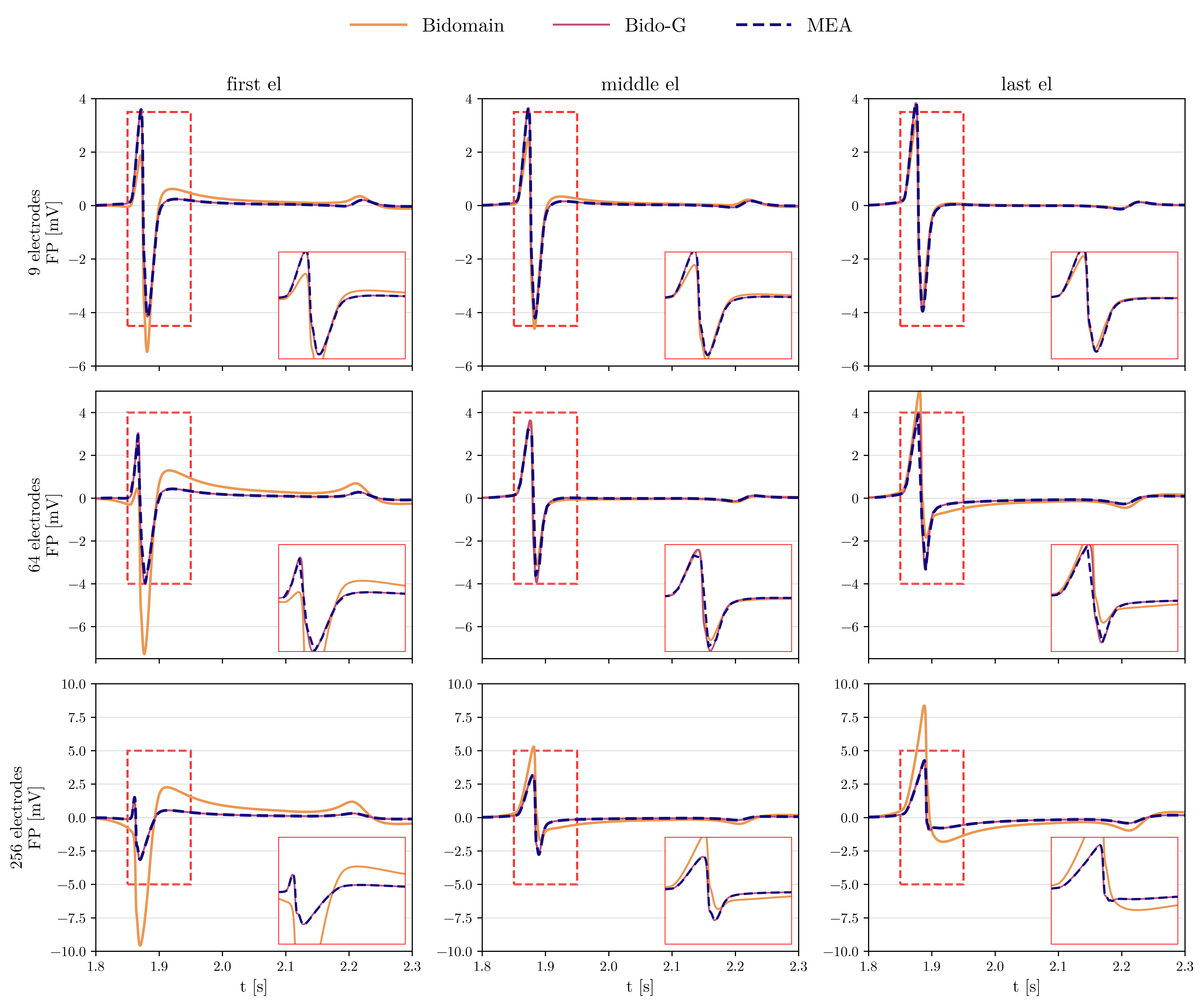}
	\caption{Qualitative comparison of the FPs ($U^k_{\mathrm{el}}$) obtained with the different models for increasing numbers of electrodes. The fully coupled MEA solution (reference FP) is compared with the post-processed signals reconstructed from the Bidomain and BIDO-G formulations. Representative electrodes are shown for each configuration (9, 64 and 256 electrodes), including peripheral and central positions (electrode 5 for $N_{\mathrm{el}} = 9$, electrode 32 for $N_{\mathrm{el}} = 64$, and electrode 128 for $N_{\mathrm{el}} = 256$). }
	\label{FP_bido_vs_mea}
\end{figure}

After establishing that the FP cannot be reliably approximated by the extracellular potential $u_e$ evaluated at the electrode location, we now compare the FPs obtained with the different modeling approaches.

In the fully coupled MEA formulation, the FP is computed as a state variable through the electrode ODEs.  
In contrast, within the Bidomain and BIDO-G models, the FP is reconstructed a posteriori by post--processing the extracellular potential $u_e$.  
Figure~\ref{FP_bido_vs_mea} reports the comparison between the fully coupled FP and the reconstructed signals for increasing numbers of electrodes.

The results show a clear distinction between the two simplified formulations.  
The post-processed signal obtained from the BIDO-G model is nearly superimposable to the FP computed with the fully coupled MEA model.  
Both amplitude and waveform morphology are in close agreement across the entire cardiac cycle.

On the contrary, the FP reconstructed from the standard Bidomain model exhibits substantial discrepancies.  
The differences are not limited to amplitude scaling, but also involve the overall waveform shape.  

A further relevant observation concerns the dependence on the number of electrodes.  
As the number of electrodes increases, the discrepancy between the standard Bidomain reconstruction and the fully coupled MEA solution becomes more pronounced.  
This trend indicates that the lack of grounding has a cumulative impact when multiple measurement sites are considered.

Importantly, the mismatch is observed independently of the spatial position of the electrode.  
The comparison includes peripheral electrodes (first and last electrode represented in first and last column in Figure~\ref{FP_bido_vs_mea} respectively), as well as centrally located ones (electrode 5 in the case of 9 electrodes, electrode 32 for 64 electrodes, and electrode 128 for 256 electrodes).  
In all configurations, the reconstructed FP from the standard Bidomain model differs significantly from the fully coupled solution, whereas the BIDO-G reconstruction remains consistent.

These results confirm that the grounding boundary condition is the key structural ingredient required to obtain quantitatively reliable FPs when electrode dynamics are not explicitly modeled.  
While the full MEA formulation provides the most physically consistent description, the BIDO-G model represents a computationally efficient alternative that preserves the accuracy of the FP, whereas the standard Bidomain model does not.

{
\subsection{Runtime}

We finally report the computational runtime of the different models. 
The computational tests were executed on a single node equipped with dual Intel Xeon Gold 6130 processors (16 cores each, 2.1 GHz), for a total of 32 CPU cores, and 768 GB of DDR4 RAM, running Rocky Linux 8.7.
Each simulation was run using 32 cores on a single node, ensuring identical hardware resources across all model configurations.

The observed differences in total runtime, computed as CPU time, are mainly related to both modeling features and algebraic properties of the resulting linear systems.}

{\color{black}
From a modeling perspective, the main distinction is between the full MEA model and the Bidomain and BIDO-G models.
In the full MEA model, one additional ODE per recording electrode is solved at each time step, and the electrode currents feed back into the equation for $u_e$.
The associated computational cost therefore depends on the number of electrodes.
The Bidomain and BIDO-G models do not include this feedback during the tissue simulation.

From an algebraic viewpoint, the main distinction is between the classical Bidomain model and the MEA and BIDO-G models.
In the latter two, grounding boundary conditions remove the non-trivial kernel of the classical Bidomain operator for $u_e$, yielding a symmetric positive definite extracellular matrix.
This allows the use of Cholesky factorization, whereas the classical Bidomain formulation requires iterative methods, unless additional constraints or boundary conditions are imposed to remove the non-trivial kernel.
AMG-preconditioned iterative methods can be applied to the linear systems for both the transmembrane and extracellular potentials in all three models, even without an appropriate treatment of the kernel in the classical Bidomain model, as the construction of the system ensures the existence of the solution.

Whenever a system matrix remains unchanged, the solver setup, i.e., the Cholesky factorization or the construction of the AMG hierarchy, can be performed once and reused throughout the simulation.
This applies to the systems for both $V$ and $u_e$ when the coefficients and boundary conditions remain fixed and, for the system for $V$, a constant time-step size is used.
}

\begin{figure}[t]
\centering
\includegraphics[width=\textwidth]{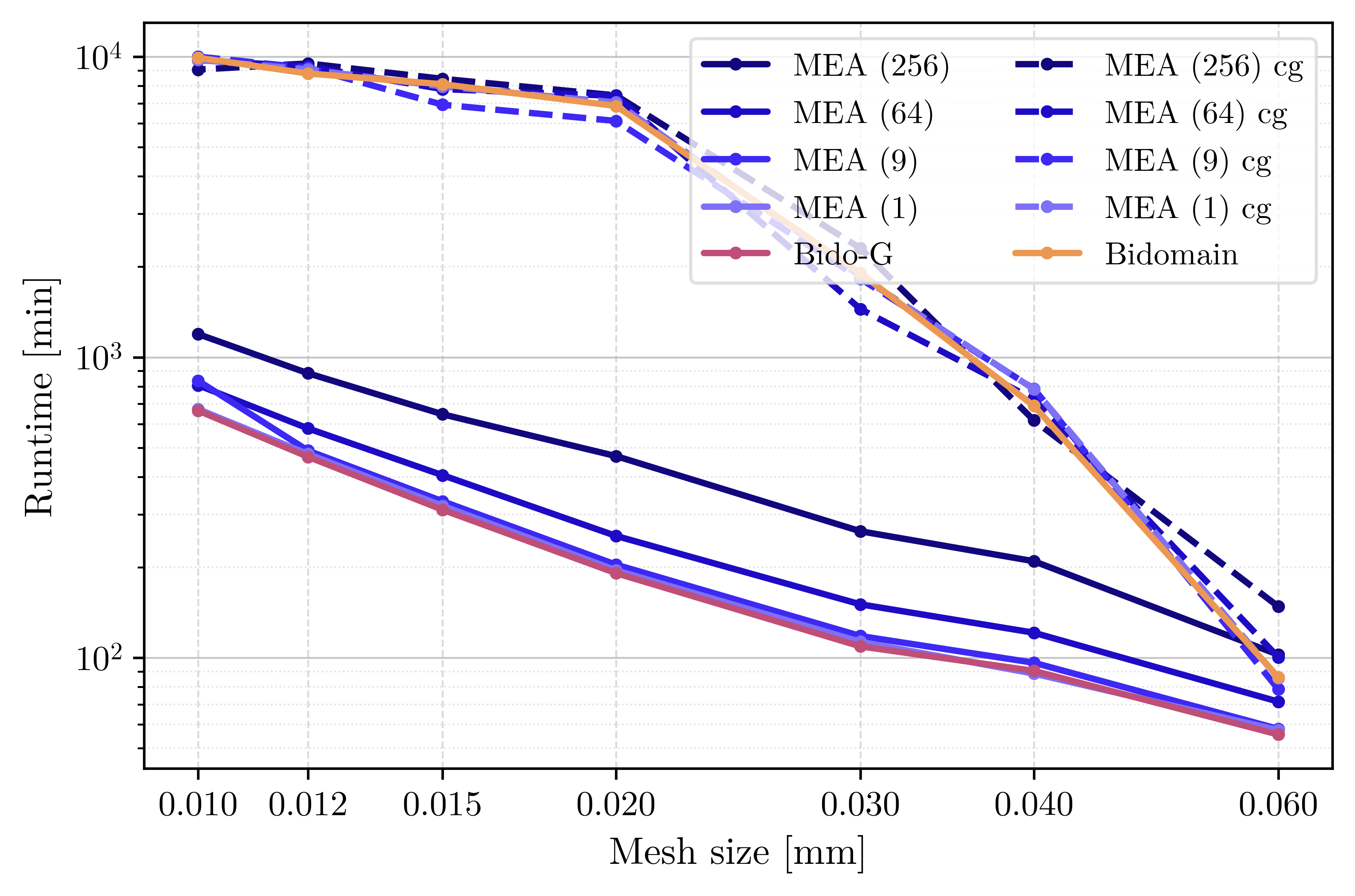}
\caption{Computational cost as a function of the mesh resolution for the different models, computed as CPU times.}
\label{runtime_vs_mesh}
\end{figure}

{\color{black}
In our simulations, we employ the Conjugate Gradient (CG) method{\color{black}, with the extracellular potential at the previous time step as initial guess, a stopping criterion on the relative residual $\|\mathbf{r}_k\|_2/\|\mathbf{b}\|_2 < 10^{-7}$, and a maximum of 1000 iterations}. 
{\color{black}During the propagation of the action potential, the number of CG iterations per time step is about 350 on the $100\times100$ mesh and increases with the mesh refinement, reaching the maximum allowed (1000) on the $600\times600$ mesh; the number of iterations is much smaller (below ten) only in the very first time steps, when the extracellular potential is still close to its initial state.} 
This iterative procedure increases the overall computational time, especially as the mesh is refined.

Figure~\ref{runtime_vs_mesh} reports the total runtime for the three models.
The results are consistent with the observations above: with the selected solvers, the standard Bidomain model becomes increasingly expensive as the mesh is refined because of the iterative solution of the singular system for $u_e$, while the MEA model incurs an additional computational cost associated with the electrode ODEs and their coupling with the tissue.
The BIDO-G formulation avoids both the singularity of the standard Bidomain formulation and the coupling with the electrode dynamics during the tissue simulation, resulting in a lower computational cost for the test cases considered.
Its computational advantage over the MEA model depends on the number of electrodes, reaching a speedup of approximately five for the configuration with 256 electrodes.

An additional practical advantage of the BIDO-G formulation is that the tissue simulation is independent of the specific MEA configuration.
Once the reaction--diffusion problem has been solved, the FPs can be computed in a post-processing step for different electrode configurations without repeating the tissue simulation.
This allows different numbers and spatial arrangements of recording electrodes to be considered, provided that the grounding configuration remains unchanged, without affecting the computational cost of the underlying PDE solution.
}

{\color{black}
An additional benchmark of the extracellular linear system is reported
in Table~\ref{tab:ue_solver_benchmark}.
For each mesh and model, we measure the one-time setup cost and the mean
wall-clock solve time over ten time steps starting with stimulation
(steps 17--26, $\Delta t=3\times10^{-4}$ s), with nine electrodes for MEA.
The relative residual tolerance is $10^{-7}$, with a limit of 2000 iterations
up to $400\times400$ and 4000 on the two finer meshes.
All measured iterative solves satisfy the tolerance.
BoomerAMG (HYPRE 3.0.0, single-threaded) preconditions CG using one cycle per
application. For BIDO, the right-hand side is projected to mean zero.
Its AMG hierarchy uses a matrix with one reference degree of freedom removed,
and the preconditioner output is projected back to mean zero.
Within each model, the solvers receive identical systems and initial guesses
given by the previous extracellular potential.
The benchmark trajectory advances using CG for BIDO and Cholesky for BIDO-G
and MEA, with Cholesky used for the transmembrane potential.
The timings cover the extracellular solver setup and solve.
Assembly, ionic and electrode updates, and file output are excluded.

\begin{table}[t]
\centering
\scriptsize
\setlength{\tabcolsep}{3pt}
\begin{tabular}{llrrrrrrr}
\toprule
& & \multicolumn{2}{c}{Setup (ms)} & \multicolumn{5}{c}{Mean per time step} \\
\cmidrule(lr){3-4}\cmidrule(lr){5-9}
Mesh & Model & Chol. & AMG & Chol. (ms) & CG iter. & CG (ms) & AMG--CG iter. & AMG--CG (ms) \\
\midrule
100$\times$100 & BIDO & -- & 30.0 & -- & 358.7 & 29.54 & 7.0 & 13.97 \\
 & BIDO-G & 28.4 & 16.1 & 3.52 & 325.1 & 25.21 & 6.0 & 10.26 \\
 & MEA & 27.5 & 15.5 & 3.40 & 325.1 & 26.78 & 6.0 & 10.72 \\
\midrule
200$\times$200 & BIDO & -- & 61.8 & -- & 721.3 & 275.58 & 8.1 & 55.86 \\
 & BIDO-G & 237.8 & 67.2 & 28.36 & 656.9 & 194.32 & 7.0 & 42.20 \\
 & MEA & 231.9 & 66.2 & 28.20 & 656.9 & 190.73 & 7.0 & 41.42 \\
\midrule
300$\times$300 & BIDO & -- & 135.3 & -- & 1088.1 & 949.21 & 9.1 & 135.96 \\
 & BIDO-G & 851.9 & 142.2 & 85.34 & 992.7 & 765.07 & 7.7 & 111.88 \\
 & MEA & 770.6 & 128.5 & 89.92 & 992.7 & 716.86 & 7.7 & 108.33 \\
\midrule
400$\times$400 & BIDO & -- & 236.3 & -- & 1458.4 & 2385.80 & 9.1 & 252.51 \\
 & BIDO-G & 2730.8 & 284.8 & 208.95 & 1333.2 & 2246.90 & 8.0 & 235.34 \\
 & MEA & 2869.0 & 255.8 & 205.96 & 1333.2 & 2099.70 & 8.0 & 211.11 \\
\midrule
500$\times$500 & BIDO & -- & 398.7 & -- & 1828.6 & 4661.60 & 9.6 & 401.14 \\
 & BIDO-G & 4698.7 & 395.1 & 389.41 & 1672.9 & 4449.70 & 9.0 & 370.14 \\
 & MEA & 4958.1 & 404.6 & 399.27 & 1672.9 & 4396.40 & 9.0 & 365.40 \\
\midrule
600$\times$600 & BIDO & -- & 575.8 & -- & 2199.5 & 8959.70 & 10.1 & 599.53 \\
 & BIDO-G & 9123.4 & 535.9 & 643.05 & 2014.7 & 8667.80 & 9.0 & 531.44 \\
 & MEA & 10146.0 & 685.2 & 648.23 & 2014.7 & 8151.30 & 9.0 & 531.93 \\
\bottomrule
\end{tabular}
\caption{{\color{black}Solve times and iteration counts are averaged over ten stimulated time steps.
AMG--CG denotes CG preconditioned by BoomerAMG.
BIDO-G and MEA share the same grounded extracellular matrix; their setup
timing differences reflect measurement variability.
These wall-clock measurements complement the full-simulation CPU timings
in Figure~\ref{runtime_vs_mesh}.}}
\label{tab:ue_solver_benchmark}
\end{table}

AMG-preconditioned CG requires between 6 and 10.1 iterations per step on
these meshes, while the unpreconditioned CG counts increase with refinement.
On the $600\times600$ mesh, AMG-preconditioned CG has a lower mean solve time
and a smaller setup cost than Cholesky for both grounded models.
}

\section{Conclusions}

In this work, we presented a detailed comparison among three models for the numerical evaluation of FP recordings in hiPSC--CM monolayers.
{
The first two are based on standard approaches used in the literature.
The first employs the classical Bidomain model and totally neglects the presence of the MEA device.
It approximates the FP at an electrode by the extracellular potential evaluated at the center of the electrode.
The second is the full MEA model, which describes the coupling between the hiPSC--CM monolayer and the MEA device.
The third model, BIDO-G, is introduced in this work and simplifies the full MEA model by neglecting the feedback of the MEA device on the electrical propagation.
The proposed model is based on two main assumptions: \textit{(i)} the grounding boundary conditions are essential for accurately describing the potential propagation in hiPSC--CM monolayers, and \textit{(ii)} the feedback of the MEA device on the electrical propagation is sufficiently small to be neglected, consistently with the fact that recording electrodes are designed to minimally perturb the electrical activity of the tissue.

Before performing a detailed comparison of the models, we studied the effect of the mesh size on fundamental quantities such as the AP upstroke and the conduction velocity.
Our results confirmed that sufficiently fine meshes are required to accurately capture both quantities.
Coarser meshes systematically underestimate the propagation speed and excessively smooth the depolarization front, in agreement with classical observations for cardiac electrophysiology models.

From a modeling standpoint, we showed that simulations based on the Bidomain model provide a good approximation of temporal quantities, such as the APD or the QRS complex.
However, the extracellular potential $u_e$ evaluated at the center of the electrode cannot be regarded as an accurate approximation of the recorded FP.
The discrepancies reach several millivolts, persist over consecutive cardiac cycles, and affect not only the signal amplitude but also its temporal profile.
We observed that these differences are independent of the mesh resolution and electrode position, indicating that they originate from the intrinsic coupling with the MEA device rather than from numerical artifacts.
In addition, the mismatch associated with the standard Bidomain model increases with the number of electrodes, further emphasizing the importance of a consistent reference potential.

In contrast, for the BIDO-G model, the reconstructed FPs are nearly superimposable on those obtained with the full MEA model.
These results indicate that the grounding boundary conditions represent the essential structural ingredient for obtaining quantitatively reliable FPs,
while the feedback of the recording electrodes on the electrical propagation in the tissue is small.
This observation supports the common experimental assumption that MEA devices act as weakly perturbative measurement systems,
providing numerical evidence in support of our hypothesis that the feedback of the recording electrodes on the electrical propagation is negligible,
at least for the realistic electrical properties considered in this work.
We also showed that this behavior is independent of the number of electrodes.
These results confirm that the BIDO-G model provides a computationally efficient surrogate that preserves the accuracy of the FP evaluations of MEA models.
Consequently, the simulation of the electrical propagation can be performed once and independently of the specific MEA configuration,
while the FPs for different numbers, locations, sizes, and shapes of the electrodes can be subsequently evaluated in a post-processing step.}

From an algebraic perspective, the BIDO-G model, thanks to the grounding boundary conditions, removes the indeterminacy of the extracellular potential that is typical of the classical Bidomain model.
In the latter, due to the absence of grounding boundary conditions, the discrete operator associated with the extracellular potential possesses a nontrivial constant kernel.
This prevents the direct application of standard direct solvers unless the zero-mean constraint is explicitly imposed.

By contrast, the grounding boundary conditions introduced in the BIDO-G and MEA formulations remove this kernel and yield a symmetric positive definite linear system.
This property allows direct factorizations to be precomputed and reused when a constant time-step size is employed.
The additional extracellular-solver benchmark shows that the resulting computational advantage depends on mesh resolution and solver choice.
Precomputed Cholesky factorizations provide competitive per-step solve times on the coarser meshes.
On the two finest meshes, BoomerAMG-preconditioned CG achieves lower mean solve times and smaller setup costs for both grounded models.

The runtime comparison highlights three computational features:
\textit{(i)} the cost of unpreconditioned CG for the standard Bidomain model increases with mesh refinement, while BoomerAMG preconditioning keeps the mean iteration count between 7 and 10.1 over the tested meshes;
\textit{(ii)} the MEA formulation introduces an additional computational cost through the electrode ODEs and their feedback into the tissue equations, while its extracellular matrix is identical to that of BIDO-G;
\textit{(iii)} the BIDO-G model avoids the electrode feedback while allowing both direct and multigrid-preconditioned iterative solvers.
The computational benefit of BIDO-G therefore derives from its independence of the electrode configuration as well as from its grounded algebraic structure.
The cost difference between the formulations also depends on the linear solver, as illustrated by the extracellular-solver benchmark, which excludes ionic and electrode updates.

From a broader perspective, this study clarifies the interplay between the modeling assumptions and the resulting algebraic structure of the Bidomain, MEA, and BIDO-G models.
The classical Bidomain model has the advantage of being independent of the MEA device, but neglects its interaction with the tissue.
The full MEA model provides the most complete physical description by explicitly accounting for the coupling between the device and the cardiac monolayer, at the cost of making each simulation dependent on the specific MEA configuration.
The BIDO-G model combines the main advantages of both approaches: it retains the effect of the grounding boundary conditions while remaining independent of the specific electrode configuration.
Consequently, a single BIDO-G simulation can be performed independently of the number, location, size, and shape of the electrodes, while different MEA configurations can be subsequently evaluated through post-processing.
{\color{black}
The present study has some limitations.
First, the analysis is restricted to two--dimensional settings.
This choice is motivated by the nature of the target application: hiPSC--CM monolayers are intrinsically two--dimensional, and a homogenized three--dimensional description of a few cell layers is of limited relevance.
Accordingly, the measured solver timings and the relative performance of direct and AMG-preconditioned iterative methods apply to the tested two--dimensional systems.
Their behavior in three--dimensional problems, where the size of the linear systems may make direct factorizations impractical, requires further investigation.
The extracellular-solver timings are based on ten time steps starting with stimulation and a single benchmark run per mesh and model; longer simulations and repeated timing measurements would be needed to characterize performance more comprehensively.
Second, only isotropic conductivities were considered.
Third, no sensitivity analysis with respect to the model parameters and no validation against experimental MEA recordings were performed; the full MEA model is taken as the numerical reference, so the results assess the BIDO-G approximation relative to it rather than against experimental data.
These aspects will be the subject of future work.}

\section*{Acknowledgement}
This project was supported by the Swiss National Science Foundation, SNSF grants 217025.

\bibliographystyle{elsarticle-num} 
\bibliography{refs}

\end{document}